\documentclass[
  aps,prd,reprint,amsmath,amssymb,
  superscriptaddress,nofootinbib
]{revtex4-2}

\usepackage{graphicx}
\usepackage{bm}
\usepackage{xcolor}
\colorlet{BLUE}{blue} 
\usepackage{booktabs}
\usepackage{array}
\usepackage{multirow}
\usepackage{hyperref}
\hypersetup{colorlinks=true,linkcolor=black,citecolor=black,urlcolor=black}

\newcommand{\fpbh}{f_{\rm PBH}}
\newcommand{\Mpbh}{M_{\rm PBH}}
\newcommand{\TBH}{T_{\rm BH}}

\newcommand{\nth}{n_{\rm e}^{\rm th}}

\newcommand{\revmath}[1]{#1}
\newcommand{\Yemit}[1]{\revmath{\mathcal{Y}_{#1}}}
\newcommand{\Spbh}{\revmath{\mathcal{S}_{e^\pm}}}
\newcommand{\qep}{\revmath{q_{e^\pm}}}
\newcommand{\Ne}{\revmath{\mathcal{N}_{e^\pm}}}
\newcommand{\mugas}{\revmath{\mu_{\rm gas}}}
\newcommand{\Bmug}{\revmath{B_{\mu{\rm G}}}}

\newcommand{\Dfid}{10^{27}\,\mathrm{cm^2\,s^{-1}}}
\begin{document}

\title{Galaxy-Cluster Cool Cores as Calorimeters of Evaporating Primordial Black Holes}

\author{Ramananda Santra}
\email{ramananda.santra@icts.res.in; Corresponding author}
\affiliation{International Centre for Theoretical Sciences, Tata Institute of Fundamental Research, Bengaluru 560089, India}

\author{Samik Mitra}
\email{samik.mitra@icts.res.in}
\affiliation{International Centre for Theoretical Sciences, Tata Institute of Fundamental Research, Bengaluru 560089, India}

\date{\today}

\begin{abstract}
Primordial black holes (PBHs) can release electrons and positrons through
Hawking evaporation. In cool-core galaxy clusters, some of the lepton kinetic
energy is transferred to the hot gas by Coulomb collisions. We examine how much
of this heating can be allowed by the observed X-ray cooling luminosity. We
calculate the complete final-state lepton emission with \textsc{BlackHawk} and
\textsc{Hazma}, use shell-dependent cooling emissivities from ACCEPT, and
model PBH injection with dark-matter rather than total-mass profiles. Lepton
escape is estimated using a local diffusion timescale. For 22 systems, assuming
Navarro--Frenk--White dark-matter profiles, a $2\,\mathrm{kpc}$ aperture and
transport boundary, and $D_0=10^{27}\,\mathrm{cm^2\,s^{-1}}$ with
energy-independent diffusion, the upper limit at $M_{\rm PBH}=10^{15}\,\mathrm{g}$ is $f_{\rm PBH}\simeq1.1\times10^{-5}$. The exact primary Hawking
spectrum yields about $4$--$7$ times more deposited power than the analytic approximation to the primary spectrum. The extra heating comes from low-energy electrons and positrons underrepresented by that approximation. Decays of unstable Hawking products add a smaller
contribution at lower PBH masses. Including line emission raises the calculated
cooling luminosities by factors of $1.8$--$4.7$ relative to free--free cooling.
The hydrostatic total-density approximation used in the earlier analysis can
also give an unphysical negative dark-matter residual after baryons are
subtracted. The limits vary by factors of several between published central
halo profiles. Varying $D_0$ from $10^{26}$ to
$10^{30}\,\mathrm{cm^2\,s^{-1}}$ changes the result more strongly, as lepton
escape becomes important. Changing the aperture between $1$ and
$10\,\mathrm{kpc}$ has a smaller, mass-dependent effect. These are limits
for the stated assumptions, not statistical confidence intervals. They are
weaker than the leading Galactic bounds but provide an independent test of
PBH heating in extragalactic gas.
\end{abstract}

\maketitle

\section{Introduction}
\label{sec:intro}

The nature of dark matter remains one of the central open problems in cosmology and particle astrophysics~\cite{BertoneHooper2018}. Among the proposed candidates, primordial black holes (PBHs) are unusual in that they require no new stable particle species: they may instead form from the collapse of sufficiently large density perturbations, phase transitions, or other nonlinear processes in the early Universe~\cite{ZeldovichNovikov, Hawking1971, CarrHawking1974, Khlopov2010, Sasaki2018review}. Interest in this possibility was renewed by the discovery of stellar-mass black-hole mergers by LIGO/Virgo~\cite{Bird2016, Sasaki2016}, and the PBH hypothesis is now tested over many decades in mass using microlensing, dynamics, accretion, gravitational waves, and radiative signatures~\cite{Carr2020, Carr2021review, Green2021review, CarrIovino2026}. Although these searches exclude PBHs as all of the dark matter over much of the parameter space, some intervals remain open or depend sensitively on the astrophysical model used to interpret the observable~\cite{Niikura2019, Brandt2016, Ali-Haimoud2017}. The lightest surviving regime is distinguished by ongoing Hawking evaporation at the present epoch.

A nonrotating black hole of present mass $\Mpbh$ has Hawking temperature (quoted below through the energy $k_B T_{\rm BH}$)
\begin{equation}
  k_B\TBH =
  \frac{\hbar c^{3}}{8\pi G \Mpbh}
  \simeq
  1.06\,\mathrm{GeV}
  \left(
    \frac{10^{13}\,\mathrm{g}}{\Mpbh}
  \right).
  \label{eq:TBH}
\end{equation}
The underlying thermal spectrum is filtered by spin-dependent greybody factors, and unstable particles emitted by sufficiently hot black holes subsequently decay or hadronise into stable final states \cite{Hawking1974, Hawking1975, Page1976, MacGibbonWebber1990, MacGibbon1991, Auffinger2023}. PBHs in the mass range considered here therefore inject electrons and positrons with characteristic kinetic energies from the sub-MeV to sub-GeV regime. Their heating impact depends on how much of the emitted lepton kinetic energy is lost through Coulomb interactions before escape. Radiative losses compete with Coulomb heating.

The strongest evaporation limits currently arise from several complementary observables. Voyager~1 measurements of the low-energy interstellar $e^-+e^+$ spectrum restrict an additional Galactic component~\cite{Boudaud2019}; the Galactic $511\,\mathrm{keV}$ line constrains the positron injection rate and its spatial distribution~\cite{Laha2019, DeRocco2019, KorwarProfumo2023}; and diffuse X-ray and $\gamma$-ray measurements probe prompt and secondary radiation~\cite{Carr2010, Ballesteros2020, ArbeyAuffingerSilk2020, Laha2020INTEGRAL, Berteaud2022}. Energy deposition into the primordial plasma provides a cosmological test~\cite{Clark2017, Stocker2018}, while recent work has sharpened Galactic charged-particle, synchrotron, and extragalactic-background constraints~\cite{DeLaTorre2024, Huang2025, DuZhou2026, Cholis2026}. Intergalactic-medium thermal histories provide another long-baseline calorimetric channel~\cite{Khan2025}. These bounds are powerful, but they do not rest on identical astrophysical assumptions. Depending on the channel, their interpretation can involve Milky Way diffusion and reacceleration, magnetic geometry, positron propagation and annihilation, unresolved source populations, diffuse foregrounds, or the thermal and ionisation history of low-density gas. A separate calorimetric observable can test the same Hawking emission without sharing all these assumptions. Cool-core galaxy clusters provide such an environment. Their central atmospheres contain dense, X-ray-bright plasma with cooling times well below the age of the system, and their density, temperature, entropy, and metallicity profiles are measured in radial bins~\cite{Peterson2006, McDonald2010, Hudson2010, Cavagnolo2009, Panagoulia2014, Donahue2026}. Electrons and positrons emitted by PBHs lose energy through Coulomb interactions, bremsstrahlung, synchrotron radiation, and inverse-Compton scattering. The Coulomb component heats the thermal gas. The X-ray luminosity measures the energy radiated from the central gas. PBH heating cannot exceed this cooling power in the comparison used here. The resulting upper limit depends on the number of PBHs in the core and on how much lepton energy is deposited before the particles escape. Galaxy clusters also provide independent probes of other dark-matter candidates, such as axion-like particles and weakly interacting massive particles (WIMP), through diffuse radio emission \cite{Santra2026_coma, SANTRA2026_a2744}.

Lee and Chan~\cite{LeeChan2021} established the basic cool-core argument for setting PBH abundance limits using four systems, an analytic primary-electron spectrum, free--free cooling, and a simplified central density construction. That calculation demonstrated that cluster thermodynamics can be sensitive to evaporating PBHs, but it also left open the ingredients that determine whether the resulting curve is a physical dark-matter constraint. In the relevant temperature range, the exact primary spectrum differs from simple analytic  approximations, and unstable Hawking products generate an additional soft $e^\pm$ component. The line-rich cooling function of $< 2$ keV plasma cannot be represented by bremsstrahlung alone. The PBH injection rate must follow the dark-matter density, not the total gravitating density. Finally, the atmosphere is a useful calorimeter only if the emitted particles remain long enough to deposit a significant fraction of their kinetic energy. 

We repeat the calculation with complete final-state $e^\pm$ emission and the cooling emissivity measured in individual X-ray shells. We use dark-matter profiles to calculate the PBH source, and show why the earlier central hydrostatic estimate cannot be used for this purpose. An NFW profile is adopted for the 22-cluster sample. We include particle escape through a local residence-time approximation and vary the diffusion coefficient. We also examine published dark-matter profiles for NGC~4636, the size of the cooling aperture, and PBH mass distributions defined at the time of observation. Section~\ref{sec:framework} describes the Hawking emission, lepton transport, X-ray cooling, and dark-matter profiles used in the calculation. Section~\ref{sec:results} presents the abundance limits and compares them with other astrophysical measurements. Section~\ref{sec:discussion} discusses what the cluster data establish and which assumptions still limit the result. Section~\ref{sec:conclusions} summarizes the conclusions. Throughout, we use a flat cosmology with $H_0=71\,\mathrm{km\,s^{-1}\,Mpc^{-1}}$, $\Omega_m=0.3$, and $\Omega_\Lambda=0.7$.

\section{Physical model}
\label{sec:framework}

\subsection{Hawking emission of electrons and positrons}
\label{sec:spectrum_method}

For a neutral, nonrotating black hole, the instantaneous Hawking emission
rate of a particle species $i$ is
\begin{equation}
 \frac{\mathrm{d}^{2}\Yemit{i}}{\mathrm{d}E\,\mathrm{d}t}
 =
 \frac{1}{2\pi\hbar}
 \frac{\Gamma_i(E,\Mpbh)}
 {\exp(E/k_B\TBH)-(-1)^{2s_i}},
 \label{eq:hawking}
\end{equation}
where $E$ is the total particle energy measured at infinity, $s_i$ is the
particle spin, and $\Gamma_i$ is the dimensionless absorption probability
summed over the relevant angular modes and internal degrees of freedom. Here $\mathcal{Y}_i$ is the number of particles of species $i$ emitted by one PBH, so its second derivative gives the emission rate per unit energy. The constants $G$, $\hbar$, $c$, and $k_B$ are Newton's constant, the reduced Planck constant, the speed of light, and Boltzmann's constant. The Hawking temperature $T_{\rm BH}$ is given in Eq.~\eqref{eq:TBH}.
Throughout this work, $\Mpbh$ denotes the present PBH mass. We assume a
Schwarzschild population with negligible charge and angular momentum.
Rotation or charge would alter the greybody factors, the relative particle
yields, and the relation between the initial and present masses, and are not included in the present calculation.

The electron and positron spectra entering the cluster-heating calculation
are not restricted to particles emitted directly at the horizon. For hotter,
lower-mass PBHs, the Hawking temperature becomes sufficient to populate
muons, hadronic states, and, above the confinement scale, quarks and gluons.
Their decays, fragmentation, and hadronisation generate additional stable
electrons and positrons. These final-state leptons generally have a broader
and softer spectrum than the direct Hawking component. This distinction is
particularly important for calorimetry: the heating contribution of a
particle is controlled not only by its injected energy but also by the
competition between Coulomb losses, radiative losses, and escape. A softer
lepton population can therefore contribute disproportionately to the
thermalised power because the fractional importance of Coulomb losses
increases toward lower kinetic energy.

We calculate the instantaneous spectra with \textsc{BlackHawk}
\cite{BlackHawk1,BlackHawk2}, using its sub-GeV interface to the
\textsc{Hazma} final-state tables \cite{Hazma}. For each PBH mass, we extract
the stable electron and positron yields and form
\begin{equation}
 \Spbh(E,\Mpbh)
 \equiv
 \frac{\mathrm{d}^{2}\Yemit{e^-}}{\mathrm{d}E\,\mathrm{d}t}
 +
 \frac{\mathrm{d}^{2}\Yemit{e^+}}{\mathrm{d}E\,\mathrm{d}t}.
 \label{eq:epm_spectrum}
\end{equation}
The spectrum $\mathcal{S}_{e^\pm}$ counts stable electrons and positrons emitted by a single PBH per unit energy and time. Here $m_e$ is the electron rest mass. In the \textsc{BlackHawk} output convention used in this analysis, the
quantity labelled ``secondary'' is the complete stable final-state spectrum:
it already includes the directly emitted primary electrons and positrons. The \textsc{BlackHawk} spectral coordinate is total energy. We retain the physical electron and positron energy range as,
\begin{equation}
 E \geq m_ec^2,
\end{equation}
and transform to kinetic energy,
\begin{equation}
 K = E-m_ec^2,
 \label{eq:kinetic_energy}
\end{equation}
before evaluating transport and energy losses. This numerical selection does not alter the electron threshold already present in the BlackHawk emission calculation. The differential spectrum is
unchanged by this translation, $\mathrm{d}\mathcal{Y}_{e^\pm}/\mathrm{d}K=\mathrm{d}\mathcal{Y}_{e^\pm}/\mathrm{d}E$, but the distinction is
essential when calculating the energy available for thermalisation. We
count only kinetic energy transferred through the loss processes described
below. The electron rest-mass energy is not available as Coulomb heat, and
we do not include the positron rest-mass contribution from eventual
annihilation in the calculated heating power. The resulting $511\,\mathrm{keV}$ photons escape from these optically thin cores. The maximum radial Thomson optical depth from the centre to $2\,\mathrm{kpc}$ is about $2.3\times10^{-4}$; the Compton cross section at $511\,\mathrm{keV}$ is smaller still. Their energy is therefore not deposited locally in any appreciable amount. 

\begin{figure*}[t]
 \centering
 \includegraphics[width=\textwidth]{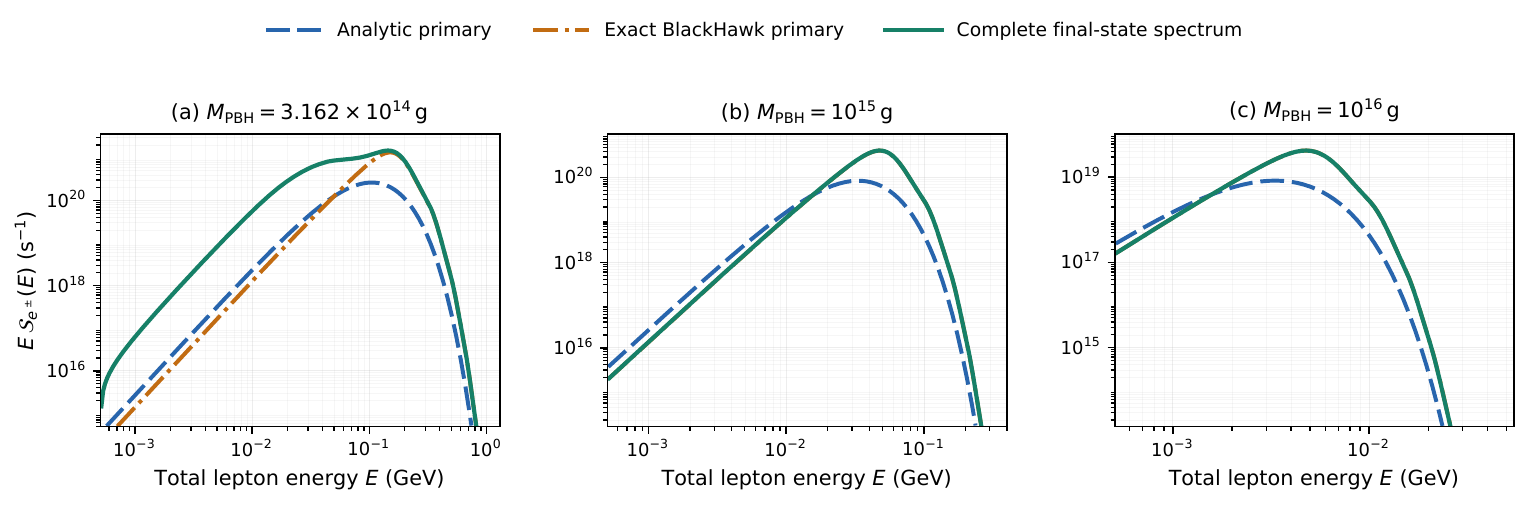}
 \caption{Electron--positron spectra emitted by one PBH, calculated for present masses of (a) $3.162\times10^{14}\,\mathrm{g}$, (b) $10^{15}\,\mathrm{g}$, and (c) $10^{16}\,\mathrm{g}$. The ordinate, $E\,\mathcal{S}_{e^\pm}(E)$, is the number emitted per second and logarithmic interval of total lepton energy. The blue dashed curve shows the analytic approximation, the orange dash-dotted curve the numerical BlackHawk primary spectrum, and the green solid curve the complete BlackHawk/Hazma final-state spectrum. The final-state output already includes direct primary leptons and is not added to them. At the lowest mass, unstable-particle decays produce a substantial low-energy contribution. The two BlackHawk curves nearly overlap at the two higher masses. The horizontal ranges differ between panels to display the spectral shapes clearly.}
 \label{fig:emission_shape}
\end{figure*}

The threshold treatment becomes increasingly important toward the upper end of the mass interval considered here. As $k_B T_{\rm BH}$ approaches the electron rest energy $m_ec^2$, the available kinetic-energy range contracts and the emission rate
becomes exponentially suppressed. We therefore perform the energy integration on the native mass-dependent spectral grid after removing
entries below $m_ec^2$, rather than extrapolating the spectrum through the threshold. The low-energy part of the emitted electron--positron spectrum is particularly important for Coulomb heating. As shown in Figure~\ref{fig:emission_shape}, the numerical primary spectrum differs from the analytic approximation, while the additional final-state contribution is more prominent at lower PBH masses. We examine how these differences affect the deposited heating power in Section~\ref{sec:spectrum_results} (Figure~\ref{fig:spectrum}).

\subsection{Lepton transport and escape}
\label{sec:transport_method}

We denote by $f_{\rm PBH}$ the fraction of the dark-matter mass density in PBHs at the time of observation. For a monochromatic PBH population, the local injection rate of stable
electrons and positrons is
\begin{equation}
 \qep(E,r)=
 \frac{\fpbh\,\rho_{\rm DM}(r)}{\Mpbh}
 \Spbh(E,\Mpbh),
 \label{eq:source}
\end{equation}
where $\rho_{\rm DM}(r)$ is the dark-matter mass density. The factor $f_{\rm PBH}\rho_{\rm DM}/M_{\rm PBH}$ is the PBH number density. Multiplying it by the single-PBH spectrum $\mathcal{S}_{e^\pm}$ gives the source $q_{e^\pm}$ per unit volume, energy, and time. We denote the steady-state lepton number density per unit energy and volume by $\mathcal{N}_{e^\pm}(E,r)$. In spherical symmetry it obeys
\begin{equation}
\begin{split}
 \frac{1}{r^2}\frac{\partial}{\partial r}
 \left[r^2D(E,r)\frac{\partial \Ne}{\partial r}\right]\\
 +\frac{\partial}{\partial E}
 \left[b(E,r)\Ne(E,r)\right]
 +\qep(E,r)=0,
\end{split}
 \label{eq:fulltransport}
\end{equation}
where $D(E,r)$ is the diffusion coefficient and
$b(E,r)\equiv-\mathrm{d}E/\mathrm{d}t>0$ is the total continuous energy-loss
rate. The diffusion term describes spatial transport, while the energy derivative follows radiative and collisional losses. Each term is a particle rate per unit volume and energy. A full solution requires regularity at the origin and an outer boundary
condition, and it couples neighbouring shells through radial diffusion.

We do not solve this spatial equation. Instead, at each radius we replace the radial diffusion term by a local loss of particles on an escape time,
\begin{equation}
 \frac{\partial}{\partial E}
 \left[
   b(E,r)\Ne(E,r)
 \right]
 -\frac{\Ne(E,r)}{t_{\rm esc}(E,r)}
 =-\qep(E,r),
 \label{eq:localtransport}
\end{equation}
For homogeneous isotropic diffusion, $R_{\rm tr}$ is the radius of an absorbing spherical transport boundary and $r<R_{\rm tr}$. The corresponding mean first-passage time is
\begin{equation}
 t_{\rm esc}(E,r)=
 \frac{R_{\rm tr}^{2}-r^{2}}{6D(E)}.
 \label{eq:firstpassage}
\end{equation}
This expression estimates how long a lepton remains in the transport region and vanishes at the outer boundary. It does not move particles between neighbouring shells, unlike a solution of
Equation~\eqref{eq:fulltransport} for spatially varying sources and losses.
We therefore refer to Equations~\eqref{eq:localtransport}--\eqref{eq:firstpassage}
as a leaky-box approximation rather than a full diffusion calculation. The
alternative lowest-mode timescale, $R_{\rm tr}^{2}/(\pi^{2}D)$, differs only
by an order-unity factor and illustrates that the inferred transport
normalization is model dependent.

We parameterize
\begin{equation}
 D(E)=D_0
 \left(
   \frac{K}{1\,\mathrm{GeV}}
 \right)^\delta,
 \qquad
 K=E-m_ec^2,
 \label{eq:diffusion}
\end{equation}
where $D_0$ sets the diffusion coefficient at $K=1\,\mathrm{GeV}$ and $\delta$ controls its energy
dependence. Transport coefficients for MeV leptons in cluster cores are poorly constrained because they depend on the magnetic geometry, turbulence, pitch-angle scattering, and possible reacceleration
\cite{Rephaeli1979, Sarazin1999, BrunettiJones2014}. The range of $D_0$ explored below tests the effect of uncertain lepton transport. It is not an observational uncertainty range. At the centre of a $2\,\mathrm{kpc}$ absorbing sphere, Eq.~\eqref{eq:firstpassage} gives $t_{\rm esc}(0)\simeq2.0\times10^8\,\mathrm{yr}$ for $D_0=10^{27}\,\mathrm{cm^2\,s^{-1}}$. For EXO~0422 at $M_{\rm PBH}=10^{15}\,\mathrm{g}$, the computed central Coulomb-loss time at the peak heating energy ($K\simeq36\,\mathrm{MeV}$) is about $2.5\times10^8\,\mathrm{yr}$. Thus escape and collisional losses can both affect the heating. The adopted $D_0$ is illustrative rather than an empirical measurement for MeV leptons in these cores. The scan from $10^{26}$ to $10^{30}\,\mathrm{cm^2\,s^{-1}}$ includes both more strongly confined and rapidly escaping particles. The calorimetric aperture is a sphere centred on the X-ray core. Its radius $R_{\rm ap}$ determines the volume over which we integrate both the X-ray cooling and PBH heating. It is distinct from the absorbing transport boundary $R_{\rm tr}$. We choose $R_{\rm ap}=2\,\mathrm{kpc}$ to examine the dense central gas on a common physical scale. This is an adopted radius, not a measured boundary of the cooling region; the aperture dependence is tested in Sec.~\ref{sec:aperture_results}. For the main calculation we set $R_{\rm tr}=R_{\rm ap}=2\,\mathrm{kpc}$ and $\delta=0$. The aperture study therefore changes
both the volume over which heating and cooling are compared and the local
escape scale. In a full spatial treatment these two radii need not coincide,
and particles may cross the calorimetric boundary before depositing their
energy.

\subsection{Lepton energy losses and gas heating}
\label{sec:loss_method}

The total continuous kinetic-energy loss rate of an electron or positron is
written as
\begin{equation}
 b(E,r)=
 b_{\rm Coul}(E,r)
 +b_{\rm brem}(E,r)
 +b_{\rm syn}(E,r)
 +b_{\rm IC}(E,r),
 \label{eq:loss_sum}
\end{equation}
where the four terms describe Coulomb interactions, bremsstrahlung,
synchrotron radiation, and inverse-Compton scattering, respectively. The
implemented expressions follow the standard treatment of relativistic
electrons in dilute thermal plasmas
\cite{BlumenthalGould1970, Rephaeli1979, Sarazin1999,
 Colafrancesco2006, BrunettiJones2014}. The explicit loss functions,
magnetic-field prescription, and numerical solution are given in
Appendix~\ref{app:microphysics}.

Only the Coulomb term is counted as heat deposited directly into the local
thermal plasma. Bremsstrahlung, synchrotron emission, and inverse-Compton
scattering remove kinetic energy from the leptons, and therefore affect the
steady-state spectrum, but the resulting photons are not assumed to deposit
their energy within the same calorimetric aperture. The PBH heating power is
therefore
\begin{equation}
\begin{split}
 L_{\rm PBH}(<R_{\rm ap})=\\
 \int_0^{R_{\rm ap}}4\pi r^2\,\mathrm{d}r
 \int_{m_ec^2}^{\infty}
 b_{\rm Coul}(E,r)\Ne(E,r)\,\mathrm{d}E,
\end{split}
 \label{eq:heating}
\end{equation}
Integrating the Coulomb energy losses of this lepton population over energy and the core volume gives the heating luminosity $L_{\rm PBH}$. The lower integration limit corresponds to zero kinetic energy
and implements the rest-mass convention introduced in
Section~\ref{sec:spectrum_method}. The positron rest-mass energy released after annihilation is also excluded from the heating power calculated here. For the adopted density profiles, the Thomson optical depth across the fiducial core is below $2.3\times10^{-4}$, so the resulting annihilation photons do not form a trapped local energy reservoir.

\subsection{X-ray cooling of cluster cores}
\label{sec:cooling_method}

The deposited PBH power in Equation~\eqref{eq:heating} is compared with the
radiative losses of the same cluster-core volume. The thermal electron
density is described by the single-$\beta$ model used for the HIFLUGCS cool-core profiles~\cite{Hudson2010}, as in the earlier calculation~\cite{LeeChan2021}
\begin{equation}
 \nth(r)=n_0
 \left[
  1+\left(\frac{r}{r_c}\right)^2
 \right]^{-3\beta/2},
 \label{eq:beta}
\end{equation}
where $n_0$, $r_c$, and $\beta$ are the central density, core radius, and
profile slope, respectively. We use the cool-core systems assembled from
the Highest X-ray Flux Galaxy Cluster Sample (HIFLUGCS) analysis \cite{Hudson2010}. The Archive of Chandra Cluster Entropy Profile Tables (ACCEPT) provides the shell emissivities used here. The sample contains the
22 objects for which the public ACCEPT products provide the shell
emissivities required for the cooling calculation. 

The radiative cooling luminosity within radius $R$ is
\begin{equation}
 L_{\rm cool}(<R)=
 \int_0^R
 \nth(r)n_{\rm H}(r)
 \Lambda[T(r),Z(r)]
 \,4\pi r^2\,\mathrm{d}r,
 \label{eq:cooling}
\end{equation}
where $n_{\rm H}$ is the hydrogen number density,
$\nth/n_{\rm H}=1.2$, and $\Lambda(T,Z)$ is the bolometric cooling function. The quantities $T(r)$ and $Z(r)$ are the temperature and metallicity of the corresponding X-ray shell. The product $n_{\rm e}^{\rm th}n_{\rm H}\Lambda$ gives the radiative power per unit volume.
Each ACCEPT spectral shell is intersected geometrically with the chosen
aperture, and its tabulated emissivity is applied only to the overlapping
volume. This preserves the shell-dependent temperature and metallicity
information, retains metal-line cooling, and avoids imposing a single
bolometric correction on systems with different core conditions. Relative to the pure free--free approximation adopted in the original cool-core analysis, the resulting $2\,\mathrm{kpc}$ cooling luminosities increase by factors of $1.8$--$4.7$, with a sample median of $2.6$. The largest corrections occur in low-temperature groups and compact cool cores, where line emission is most important and where the dark-matter-to-cooling ratio would otherwise appear especially favourable.

The density and emissivity inputs have different radial resolutions. The
$\beta$ model in Equation~\eqref{eq:beta} is evaluated continuously, whereas
the ACCEPT temperature, metallicity, and emissivity are constant within each
spectral shell. The outer radius of the innermost emissivity shell for each system is listed with the remaining input parameters in Table~\ref{tab:sample} of Appendix~\ref{app:sample}. This distinction is particularly relevant for EXO~0422: its imaging-based density profile is resolved on the fiducial aperture scale, but its innermost emissivity shell extends beyond $2\,\mathrm{kpc}$.

\subsection{Dark-matter distribution in cluster cores}
\label{sec:halo_method}

For all 22 clusters we adopt a Navarro--Frenk--White (NFW) halo,
\begin{equation}
 \rho_{\rm NFW}(r)=
 \frac{\rho_s}{(r/r_s)(1+r/r_s)^2},
 \label{eq:nfw}
\end{equation}
Here $\rho_s$ is the characteristic dark-matter density and $r_s$ is the scale radius. We define $M_{200}$ as the mass enclosed by $r_{200}$, where the mean density is 200 times the critical density, and $c_{200}=r_{200}/r_s$ as the concentration. Their values are obtained from the adopted
mass--temperature and concentration--mass relations
\cite{NFW1997, Vikhlinin2006, Arnaud2005, Duffy2008, DuttonMaccio2014}.
These parameters come from large-scale halo relations that need not describe the central kiloparsecs, where baryons are important. The extrapolated NFW density is an assumption, not a direct measurement of the dark matter within the aperture.

The isothermal-$\beta$ hydrostatic expression used in the \cite{LeeChan2021} is
\begin{equation}
 \rho_{\rm HSE,tot}(r)=
 \frac{3\beta k_BT_0}{4\pi G\mugas m_p}
 \frac{3r_c^2+r^2}{(r_c^2+r^2)^2}.
 \label{eq:hse}
\end{equation}
Here $T_0$ is the isothermal gas temperature, $\mu_{\rm gas}$ is the mean molecular weight, and $m_p$ is the proton mass. Temperatures quoted in keV in Table~\ref{tab:sample} refer to $k_BT_0$. Under its assumptions, Equation~\eqref{eq:hse} describes the total
gravitating density. In the central galaxy, this includes stars, gas, and
dark matter, so it cannot be inserted directly into
Equation~\eqref{eq:source}. Published stellar-mass models for NGC~4636,
NGC~507, NGC~1550, A262, and MKW~4 show that the stellar density alone can
exceed this analytic total-density proxy within the fiducial aperture
\cite{LoewensteinMushotzky2003, Gastaldello2007, DulloGraham2013}. The
baryon-subtracted residual then becomes negative. This does not indicate an
absence of dark matter; rather, it shows that the simplified isothermal
hydrostatic model does not provide a physically usable estimate of the dark-matter density. For direct profile tests, we use the generalised family
\begin{equation}
 \rho_\zeta(r)=\rho_s
 \left(\frac{r}{r_s}\right)^{-\zeta}
 \left(1+\frac{r}{r_s}\right)^{\zeta-3},
 \label{eq:gnfw}
\end{equation}
where $\zeta=0$, $1$, and $1.5$ represent cored, NFW-like, and steeper inner
profiles, respectively. The inner logarithmic density slope is $-\zeta$. The normalisation and scale radius are taken from the published
NGC~4636 mass models rather than adjusted to reproduce the PBH bound.
These models quantify the effect of the central halo profile, but they are
not used to replace the NFW full-sample envelope on an object-by-object
basis.

\subsection{Upper limits on the PBH dark-matter fraction}
\label{sec:ceiling_method}

For each cluster $i$, we require PBH heating not to exceed the radiative cooling power remaining after other sources of heating are included,
\begin{equation}
\begin{split}
 \fpbh\,L_{{\rm PBH},i}(<R;\fpbh=1)\\
 \leq L_{{\rm cool},i}(<R)-L_{{\rm other},i}(<R),
\end{split}
 \label{eq:ceiling}
\end{equation}
where $L_{{\rm other},i}$ denotes any independently established non-PBH
heating deposited within the same aperture. We set $L_{{\rm other},i}=0$ in the main calculation and allow PBHs to supply the entire cooling luminosity. Any positive contribution from an additional heating
channel would reduce the power available to PBHs and tighten the resulting
upper limit. The individual upper limits and their minimum at each PBH mass are
\begin{align}
 f_{{\rm max},i}(M)=
 \frac{L_{{\rm cool},i}}
 {L_{{\rm PBH},i}(\fpbh=1)},\\
 f_{\rm env}(M)=\min_i f_{{\rm max},i}(M).
 \label{eq:envelope}
\end{align}
Here $f_{{\rm max},i}$ denotes the result for cluster $i$. The sample limit $f_{\rm env}$ is the smallest of these values at each mass, not a statistical average. Adding more
clusters does not necessarily produce an $N_{\rm cl}^{-1/2}$ improvement; here $N_{\rm cl}$ is the number of clusters. A new object
changes the result only over the mass range where it is a more effective
calorimeter than every cluster already in the sample.

Equation~\eqref{eq:envelope} is evaluated deterministically from the
tabulated inputs. The legacy sample does not provide a common covariance
model for $n_0$, $r_c$, $\beta$, the shell emissivities, halo mass,
concentration, centring, and stellar subtraction. We therefore do not
interpret the resulting curve as a 90 or 95 per cent confidence exclusion.
Grid-convergence and leave-one-out tests establish numerical reproducibility
within the adopted model, but they do not substitute for a joint uncertainty
propagation performed before taking the sample minimum.

\section{Results}
\label{sec:results}

\begin{figure*}[t]
 \centering
 \includegraphics[width=\textwidth]{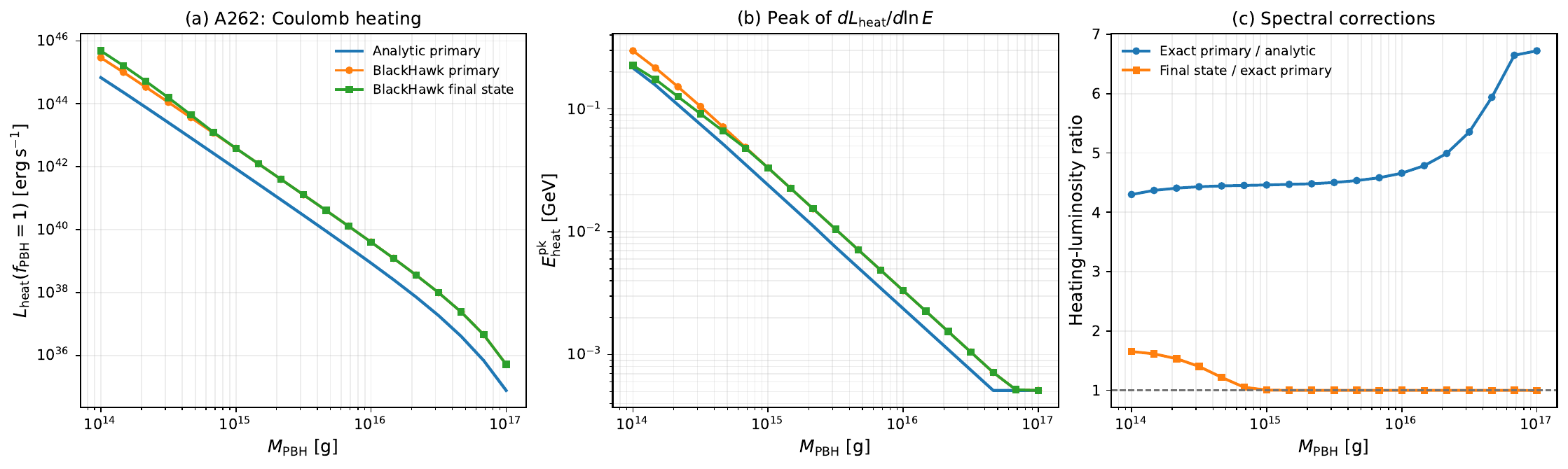}
 \caption{\textit{Left:} Coulomb-heating luminosity of A262, assuming PBHs make up all the dark matter, versus PBH mass at the time of observation. The blue solid curve uses the analytic primary spectrum, orange circles the exact \textsc{BlackHawk} primary spectrum, and green squares the complete \textsc{BlackHawk} final-state spectrum. \textit{Middle:} total lepton energy $E_{\rm heat}^{\rm pk}$ where the deposited heating per logarithmic energy interval, $\mathrm{d}L_{\rm heat}/\mathrm{d}\ln E$, peaks. Colours and markers match the left panel. \textit{Right:} ratios of heating luminosities. Blue circles show exact primary divided by analytic primary, while orange squares show complete final state divided by exact primary. The grey horizontal dashed line denotes unity. The blue ratio measures the correction from the exact primary spectrum. The orange ratio isolates the additional final-state yield from decays and hadronisation. All panels use the same A262 gas, halo, and transport inputs.}
 \label{fig:spectrum}
\end{figure*}

\subsection{Hawking electron--positron spectra and Coulomb heating}
\label{sec:spectrum_results}

The emitted lepton spectrum also shifts to lower energy as the PBH mass increases. 
The peak of the final-state electron--positron energy spectrum, $E\mathcal{S}_{e^\pm}$, shifts to lower energies with increasing PBH mass, from approximately $0.143\,\mathrm{GeV}$ at $M_{\rm PBH}=3.162\times10^{14}\,\mathrm{g}$ to $0.047\,\mathrm{GeV}$ at $10^{15}\,\mathrm{g}$ and $0.0048\,\mathrm{GeV}$ at $10^{16}\,\mathrm{g}$. These are peaks of the injected spectrum per logarithmic energy interval, not peaks of the Coulomb heating. The spectrum does not have an identical shape at all masses because the relative contributions of unstable-particle decays depend on the Hawking temperature. The spectra in Figure~\ref{fig:emission_shape} show a strong low-energy contribution from secondary leptons at $3.162\times10^{14}\,\mathrm{g}$. At $10^{15}$ and $10^{16}\,\mathrm{g}$, the complete final-state spectrum is nearly identical to the numerical primary spectrum. The analytic primary approximation differs in its spectral shape from the numerical calculation at all three masses.

The assumed Hawking spectrum directly affects the Coulomb heating power. Holding the A262 atmosphere and source profile fixed, the three spectral
prescriptions yield the same rapid decline of the Coulomb-heating power with
increasing PBH mass, but substantially different normalisations
(Figure~\ref{fig:spectrum}, left). Replacing the analytic primary
approximation with the exact \textsc{BlackHawk} primary spectrum increases
the deposited power by a factor of approximately $4.3$ at
$\Mpbh=10^{14}\,\mathrm{g}$. The correction remains close to $4.5$ through
most of the displayed interval and rises to about $6.7$ near
$10^{17}\,\mathrm{g}$. The exact treatment of the primary spectrum is
therefore the dominant particle-physics correction to the heating
normalization.

The characteristic energy of the particles responsible for the deposited
heat decreases systematically with PBH mass, as shown in Figure~\ref{fig:spectrum} (middle). At $\Mpbh\sim10^{14}\,\mathrm{g}$, the maximum of $\mathrm{d}L_{\rm heat}/\mathrm{d}\ln E$ occurs at
$E\simeq0.2$--$0.3\,\mathrm{GeV}$, depending on the adopted spectrum. The
complete final-state yield places this maximum below that obtained from the
exact primary spectrum, showing that decays and hadronisation redistribute
part of the heating contribution toward softer leptons. As the Hawking
temperature decreases, the three peak energies converge and approach the
electron rest-energy threshold near the upper end of the plotted mass
range.

The heating ratios separate the two spectral effects directly
(Figure~\ref{fig:spectrum}, right). The exact-primary correction remains a
factor of several throughout the displayed range. By contrast, the complete
final-state yield increases the heating by about $65\%$ at
$\Mpbh=10^{14}\,\mathrm{g}$, but this contribution falls rapidly and becomes
negligible near and above $\Mpbh\sim10^{15}\,\mathrm{g}$. The reconstruction
therefore cannot be summarized as a single ``secondary-particle boost'':
the principal change comes from the exact primary spectrum, while unstable
particle channels provide an additional lower-mass correction. We use the complete final-state spectrum once and do not add the primary output to it again.

\begin{figure*}[t]
 \centering
 \includegraphics[width=\textwidth]{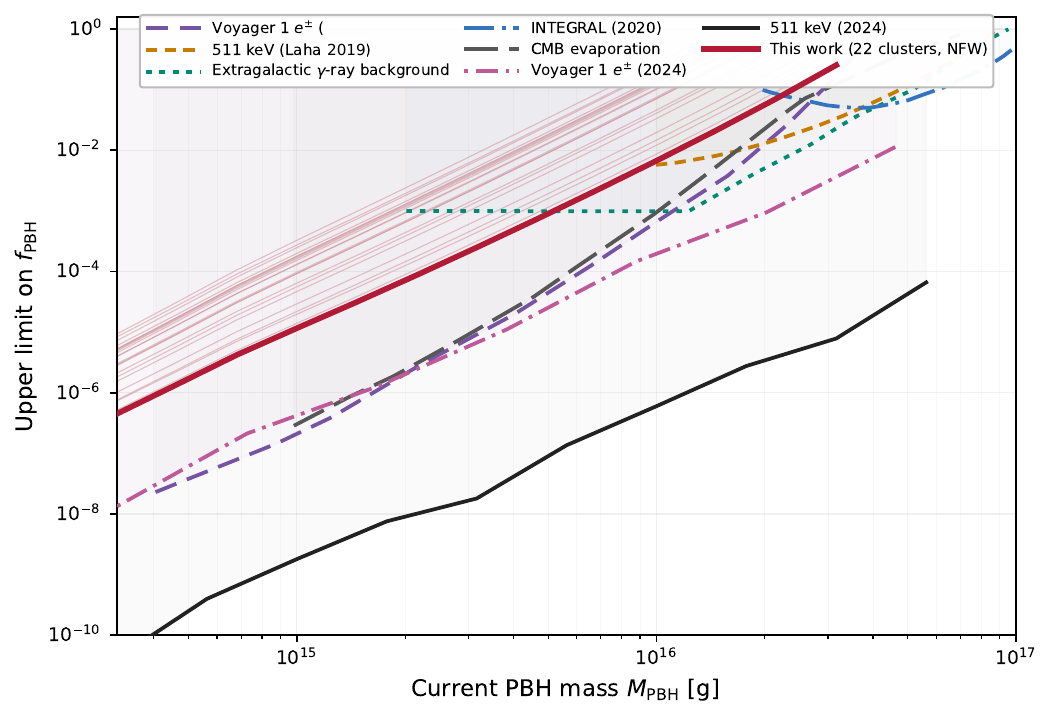}
 \caption{Monochromatic upper limit on the PBH fraction versus PBH mass at the epoch of observation. Thin pale-red curves show individual clusters and the thick dark-red curve shows their pointwise minimum. All cluster curves use NFW dark matter, $R_{\rm ap}=R_{\rm tr}=2\,\mathrm{kpc}$, $D_0=10^{27}\,\mathrm{cm^2\,s^{-1}}$, and $\delta=0$. Published constraints are identified by both colour and line pattern: Voyager 2019 (purple long-dashed), the Laha $511\,\mathrm{keV}$ result (ochre short-dashed), the extragalactic $\gamma$-ray background (green dotted), INTEGRAL (blue dash-dotted), CMB evaporation (grey long-dashed), Voyager 2024 (pink patterned), and the updated $511\,\mathrm{keV}$ result (black solid)~\cite{Boudaud2019,Laha2019,Lehmann2018,Laha2020INTEGRAL,Clark2017,DeLaTorre2024}. Faint shading above each external curve denotes the parameter range excluded in its original analysis.}
 \label{fig:money}
\end{figure*}

\subsection{Monochromatic PBH limits and previous constraints}
\label{sec:mono}

We adopt the same parameters for the full sample, with
$R_{\rm ap}=R_{\rm tr}=2\,\mathrm{kpc}$, $D_0=\Dfid$, and $\delta=0$. The envelope is a deterministic limit for those inputs, not a 90 or 95 per cent confidence-level exclusion. For $M_{\rm PBH}=10^{15}\,\mathrm{g}$, the NFW sample limit is $f_{\rm env}=1.16\times10^{-5}$, set by EXO~0422. This is the quoted result near $10^{15}\,\mathrm{g}$, not the minimum over the plotted mass interval. The limit becomes smaller toward lower PBH masses and reaches $4.50\times10^{-7}$ at the lowest calculated mass, $3.162\times10^{14}\,\mathrm{g}$. These values refer to the PBH masses at the epoch of observation. At larger masses, the limit rises rapidly as the Hawking power
declines and the emitted lepton spectrum approaches the electron threshold.
At the lowest masses shown, the instantaneous emission is
stronger, although the calculation becomes increasingly sensitive to PBH
mass evolution and to the lower-energy coverage of the final-state tables.

The individual cluster limits lie fairly close to the lowest curve (Figure~\ref{fig:money}). The thick red curve shows $f_{\rm env}$, the smallest of the individual limits $f_{\rm PBH}^{\max}$ at each mass [Eq.~\eqref{eq:envelope}]. Most systems give weaker upper limits,
while a small group of cool cores remains close to the lower envelope over
the full mass range. Although EXO~0422 sets the lower limit at the representative masses quoted above, removing the most constraining object at each mass weakens the envelope by no more than a factor of about $1.3$; the numerical convergence and envelope-stability checks are summarised in Table~\ref{tab:validation} of
Appendix~\ref{app:microphysics}. The constraint is therefore not produced by a single isolated curve within the adopted NFW construction, even though the sample minimum is set by one object at any given mass. The same figure places the cool-core envelope alongside representative Galactic, diffuse-photon, and cosmological limits. The cluster curve lies above the strongest Voyager, $511\,\mathrm{keV}$, and recent multi-messenger constraints over most of the displayed interval (Figure~\ref{fig:money}). The shaded regions denote the parameter space excluded in the corresponding published analyses. The external limits use different data and statistical methods, so we compare the curves without combining them. The changes to the earlier cluster calculation do not amount to one common scaling factor. Calculating the cooling luminosity, final-state emission, and deposited heat together changes both the normalisation and the mass dependence of the resulting envelope.

\begin{figure*}[t]
 \centering
 \includegraphics[width=\textwidth]{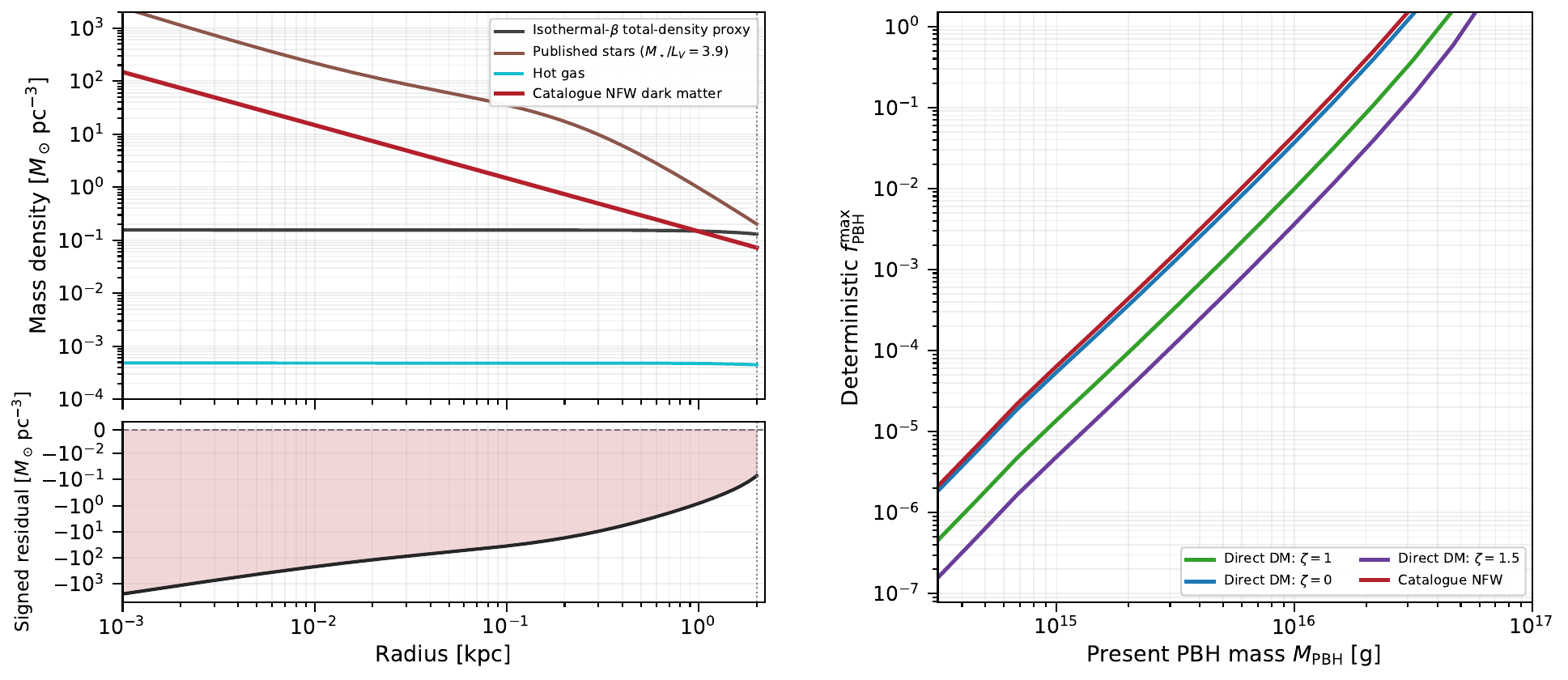}
 \caption{NGC~4636 central mass-profile test. \textit{Upper left:} radial mass density versus radius. The black curve is the analytic isothermal-$\beta$ hydrostatic total-density proxy, the brown curve the published stellar component, the cyan curve the hot gas, and the red curve the catalogue NFW dark matter. \textit{Lower left:} signed residual $\rho_{\rm HSE,tot}-\rho_\star-\rho_{\rm gas}$ on a symmetric logarithmic scale; the shaded negative region shows that the analytic hydrostatic expression cannot provide a physical central dark-matter density. \textit{Right:} PBH fraction upper limit versus present mass. Green, blue, and purple curves use the published direct dark-matter profiles with inner slopes $\zeta=0$, $1$, and $1.5$, respectively. The red curve uses the adopted catalogue NFW halo. All right-panel curves use the same cooling and escape prescription. More centrally concentrated dark matter increases the PBH source and lowers its allowed fraction.}
 \label{fig:profile}
\end{figure*}

\subsection{Effect of the central dark-matter distribution}
\label{sec:structure}

We next examine how the assumed central dark-matter distribution affects the result. NGC~4636 provides a useful reference because published
stellar, gaseous, and dark-matter mass models are available on kpc scales. Within the aperture used here, the stellar density is comparable to,
and over most radii exceeds, the total gravitating density inferred from the
isothermal-$\beta$ expression used in \cite{LeeChan2021} (Figure~\ref{fig:profile}, upper left). After
subtracting the stellar and hot-gas components, the nominal residual
$\rho_{\rm HSE,tot}-\rho_\star-\rho_{\rm gas}$ is negative across nearly the
entire inner $2\,\mathrm{kpc}$ (Figure~\ref{fig:profile}, lower left). The lower-left panel retains the sign of this residual, showing where the hydrostatic estimate fails to give a physical dark-matter density.

The published dark-matter profiles give different PBH
upper limits with the same emission, cooling, and transport assumptions
(Figure~\ref{fig:profile}, right). The cored model with $\zeta=0$ contains the
least dark matter within the central aperture and therefore gives the weakest
limit. The NFW-like case with $\zeta=1$ increases the enclosed source term,
while the steeper $\zeta=1.5$ profile produces the lowest upper limit throughout
the displayed mass range. The curves have similar shapes because they use the same Hawking spectrum and transport prescription. Their different amplitudes mainly reflect the amount of dark matter inside the aperture. At fixed PBH mass, the published halo mass models span a factor of several in the inferred abundance upper limit. This spread is larger than the numerical integration uncertainty and exceeds much of the variation obtained by changing the aperture within the tested range. The catalogue NFW curve lies within the profile-dependent band for NGC~4636, but this agreement is object-specific. NGC~4636 does not define the lower envelope of the complete sample, so the calculation does not transfer its measured profile range to EXO~0422 or to the other clusters lacking comparable central
mass models.

\begin{figure*}[t]
 \centering
 \includegraphics[width=\textwidth]{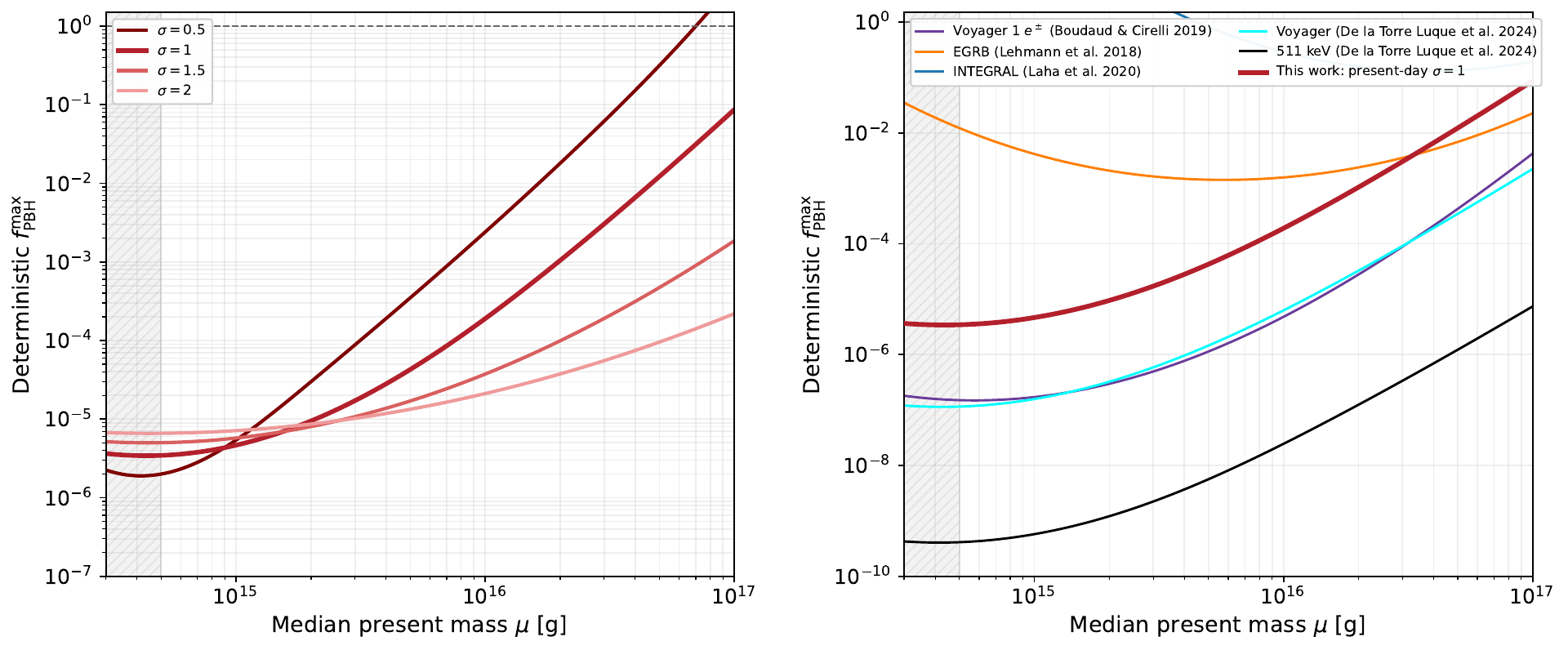}
 \caption{The horizontal coordinate is the median current PBH mass $\mu$, and the vertical coordinate is the upper PBH dark-matter fraction. \textit{Left:} cool-core sample envelopes for
$\sigma=0.5$, $1$, $1.5$, and $2$, shown by the dark-to-light red solid curves; the $\sigma=1$ curve is emphasized by the larger line width. For each $(\mu,\sigma)$, the complete finite positive monochromatic response of every cluster, including values with $f_{{\rm max},i}>1$, is integrated before the pointwise sample minimum is taken. \textit{Right:} the cool-core result for $\sigma=1$ compared with current log-normal recasts of Voyager 2019 (purple), the extragalactic gamma-ray background (orange), \textit{INTEGRAL} (blue), Voyager 2024
(cyan), and the updated $511\,\mathrm{keV}$ constraint (black)
\cite{Boudaud2019,Lehmann2018,Laha2020INTEGRAL,DeLaTorre2024}. The hatched band at $\mu<5\times10^{14}\,\mathrm{g}$ is not an exclusion. It denotes median masses for which evaporation can appreciably change a formation-era log-normal distribution.}
 \label{fig:emf}
\end{figure*}

\subsection{Extended PBH mass distributions}
\label{sec:emf}

We now consider PBHs with a range of masses at the epoch of observation. We adopt the log-normal
mass-fraction distribution
\begin{align}
 \psi(M|\mu,\sigma)=
 \frac{1}{\sqrt{2\pi}\sigma M}
 \exp\!\left[-\frac{\ln^2(M/\mu)}{2\sigma^2}\right], \\
 \int_0^\infty\psi(M)\,\mathrm{d}M=1,
 \label{eq:lognormal}
\end{align}
where $\mu$ is the median current PBH mass and $\sigma$ is the
logarithmic width. For cluster $i$, the corresponding abundance upper limit is
\begin{equation}
 \frac{1}{f_{{\rm ext},i}(\mu,\sigma)}=
 \int_0^\infty
 \frac{\psi(M|\mu,\sigma)}
 {f_{{\rm max},i}(M)}\,\mathrm{d}M.
 \label{eq:emf}
\end{equation}
Equation~\eqref{eq:emf} is evaluated separately for every cluster before the
sample minimum is taken
\cite{Carr2017,Bellomo2018,Lehmann2018}. Integrating the pointwise
monochromatic envelope instead would combine the responses of different
clusters across the mass distribution and would not correspond to any
single calorimeter.

All finite positive monochromatic values enter the integral, including
$f_{{\rm max},i}>1$. Such points do not constrain a monochromatic PBH
population by themselves, but they still represent a finite heating response
and therefore contribute through
$1/f_{{\rm max},i}$. Probability outside the calculated monochromatic grid
remains part of the normalized mass function but contributes zero inverse
sensitivity; the distribution is not renormalized over the available
interval. The finite-support prescription is detailed in
Appendix~\ref{app:massfunction}.

The effect of the width $\sigma$ depends on the median mass
(Figure~\ref{fig:emf}, left). Near the lowest PBH masses included in the monochromatic grid,
broader distributions give weaker upper limits because a larger fraction of
their probability lies below the monochromatic support. The minima are
$f_{\rm PBH}^{\max}=1.9\times10^{-6}$ for $\sigma=0.5$ at
$\mu\simeq4.2\times10^{14}\,\mathrm{g}$,
$3.4\times10^{-6}$ for $\sigma=1$ at
$\mu\simeq4.4\times10^{14}\,\mathrm{g}$,
$5.0\times10^{-6}$ for $\sigma=1.5$, and
$6.6\times10^{-6}$ for $\sigma=2$, with the latter two minima occurring at
approximately the same median mass. At larger $\mu$, the ordering reverses:
a broader distribution places more weight in the lower-mass region where
Hawking injection is stronger, and the resulting upper limit can lie well below
that of a narrow distribution. EXO~0422 defines the sample envelope for all
four widths over the plotted range.

For $\sigma=1$, the cool-core result is compared with representative
external limits recast through the same inverse-integral prescription
(Figure~\ref{fig:emf}, right). The Voyager, diffuse-background,
\textit{INTEGRAL}, and updated $511\,\mathrm{keV}$ source tables are each
integrated over their native finite support
\cite{Boudaud2019,Lehmann2018,Laha2020INTEGRAL,DeLaTorre2024}. These recasts
place the published monochromatic curves on a common current
mass-function basis, although their original likelihoods and nuisance
parameters have not been re-evaluated.

The minima of the cluster curves lie within the hatched low-mass region,
where Hawking evolution can substantially reshape a formation-era
distribution. They should therefore be interpreted as phenomenological
current upper limits rather than direct constraints on an unevolved
primordial log normal. The mapping between formation- and current mass
functions is summarized in Appendix~\ref{app:massfunction}.

\begin{figure*}[t]
 \centering
 \includegraphics[width=\textwidth]{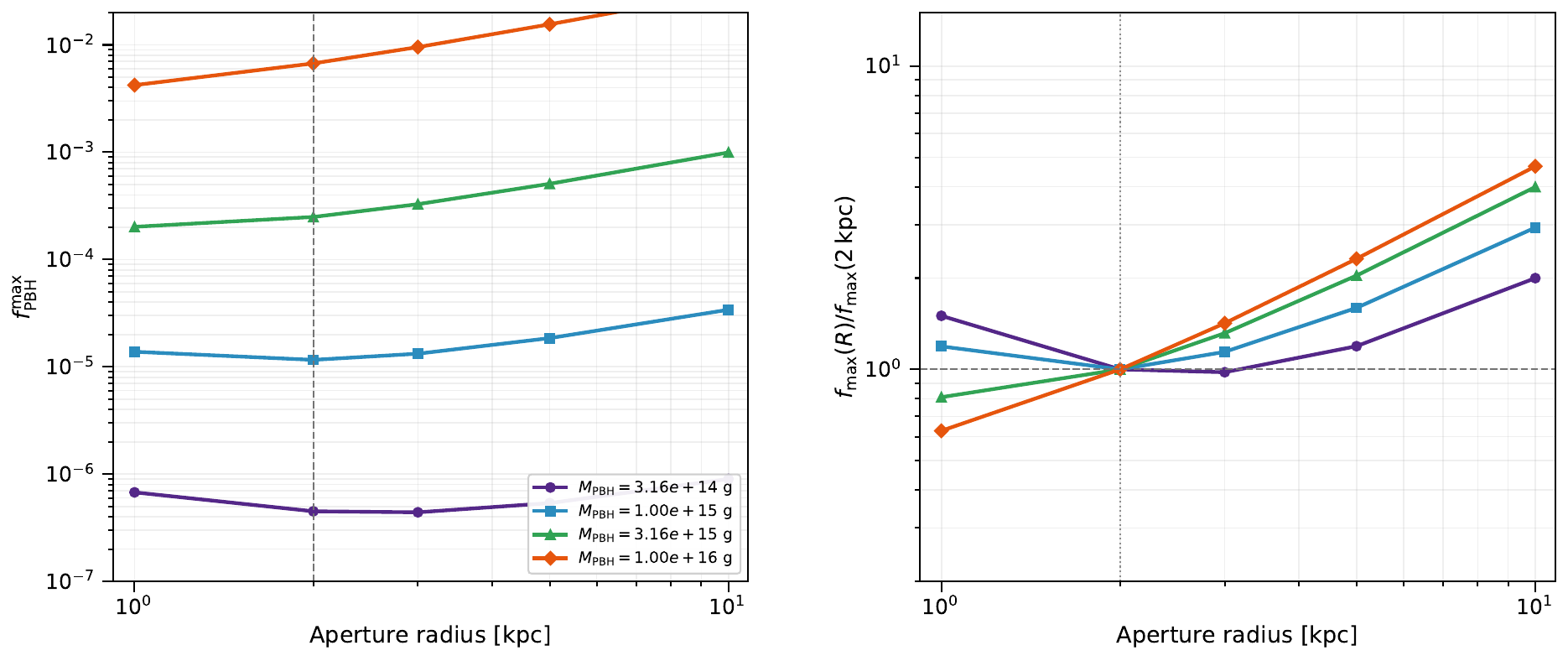}
 \caption{PBH abundance limits as the cooling aperture changes. \textit{Left:} the upper limit for $M_{\rm PBH}=3.16\times10^{14}\,\mathrm{g}$ (purple circles), $10^{15}\,\mathrm{g}$ (blue squares), $3.16\times10^{15}\,\mathrm{g}$ (green triangles), and $10^{16}\,\mathrm{g}$ (orange diamonds). \textit{Right:} each curve divided by its value at $R_{\rm ap}=2\,\mathrm{kpc}$. The vertical reference lines mark $2\,\mathrm{kpc}$, and the horizontal dashed line on the right marks a ratio of unity. We set $R_{\rm tr}=R_{\rm ap}$ at every radius, so changing the aperture also changes the particle residence time.}
 \label{fig:aperture}
\end{figure*}

\subsection{Dependence on the aperture radius}
\label{sec:aperture_results}

After fixing the spectral and halo prescriptions, we examine how the
calorimetric upper limit changes with the size of the central region. At each
aperture, the cooling luminosity, PBH source term, energy losses, and escape
time are recalculated before constructing the sample envelope; the curves
are therefore not rescaled versions of the adopted $2\,\mathrm{kpc}$
result. The absolute upper limits vary smoothly between $1$ and $10\,\mathrm{kpc}$
(Figure~\ref{fig:aperture}, left). For
$\Mpbh=3.16\times10^{14}\,\mathrm{g}$, the envelope decreases slightly from
$1$ to $2$--$3\,\mathrm{kpc}$ before rising at larger radius. A similar but
shallower minimum is present near $2\,\mathrm{kpc}$ for
$\Mpbh=10^{15}\,\mathrm{g}$. By contrast, the upper limits at
$\Mpbh=3.16\times10^{15}\,\mathrm{g}$ and
$10^{16}\,\mathrm{g}$ increase more steadily across the sampled apertures.
The adopted radius consequently lies close to the minimum for the two
lower-mass curves, while the higher-mass results already weaken as the
aperture is enlarged.

Normalizing each curve to its value at $2\,\mathrm{kpc}$ makes the relative
variation clearer (Figure~\ref{fig:aperture}, right). Moving inward to
$1\,\mathrm{kpc}$ changes the envelope by less than a factor of about
$1.5$ across the four representative masses. At $10\,\mathrm{kpc}$, the
upper limit is weaker by approximately a factor of $2$ for
$\Mpbh=3.16\times10^{14}\,\mathrm{g}$, rising to about $3$, $4$, and $5$
for the successively larger masses. The effect of the aperture is mass dependent and cannot be obtained by simply scaling the heating with volume. The different trends arise from the radial balance among the centrally concentrated NFW source, the gas-density-weighted cooling luminosity, and the residence time set by the absorbing boundary. Reducing the aperture lowers the cooling budget but also shortens the available transport volume, whereas at larger radius the added radiative losses can grow faster than the deposited PBH power. In this calculation $R_{\rm tr}=R_{\rm ap}$ throughout, so the curves describe the combined variation of the calorimetric volume and the adopted escape scale.

\begin{figure*}[t]
 \centering
 \includegraphics[width=\textwidth]{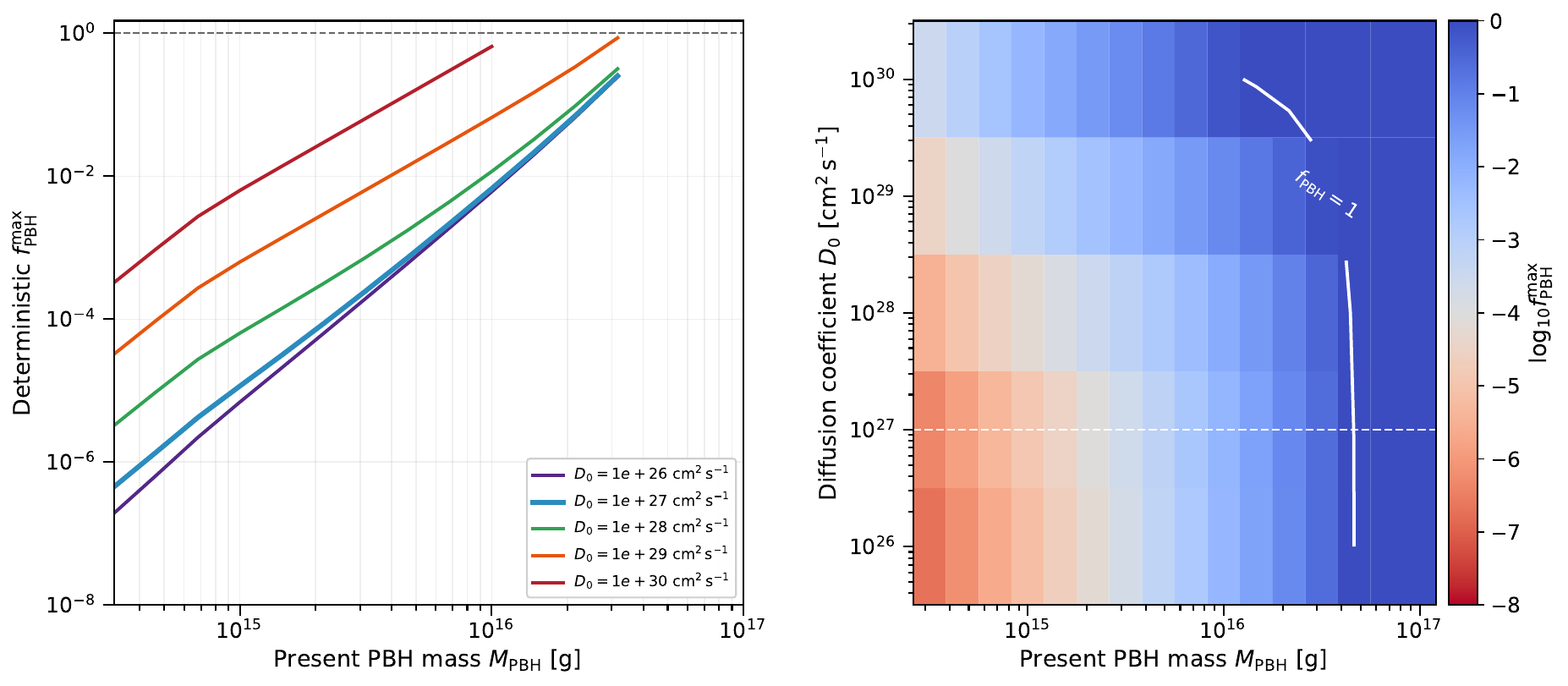}
 \caption{\textit{Left:} Directly computed monochromatic
 abundance constraints for $D_0=10^{26},\,10^{27},\,10^{28},\,10^{29},$ and
 $10^{30}\,\mathrm{cm^2\,s^{-1}}$, shown as the purple, blue, green, orange,
 and red curves, respectively, for $\delta=0$. Increasing $D_0$ weakens the
 upper limit by shortening the lepton residence time and reducing the
 Coulomb-deposited fraction. Portions with $f_{\rm PBH}^{\max}>1$ are omitted
 because they do not constrain the PBH abundance. \textit{Right:} the same
 calculations displayed on the $(\Mpbh,D_0)$ grid as
 $\log_{10}f_{\rm PBH}^{\max}$. The dashed horizontal line marks the adopted diffusion coefficient, $D_0=10^{27}\,\mathrm{cm^2\,s^{-1}}$, and the white contour marks
 $f_{\rm PBH}^{\max}=1$. Values above unity are saturated at
 $\log_{10}f_{\rm PBH}^{\max}=0$. The coloured cells correspond to directly
 computed grid points, while the contour is drawn only as a visual guide. Values above unity do not rule out any physical PBH dark-matter fraction.
 }
 \label{fig:transport}
\end{figure*}

\subsection{Dependence on lepton diffusion}
\label{sec:transport_results}

Changing the assumed diffusion coefficient has the largest effect on the calculated PBH limits. Varying the diffusion
normalization across $D_0=10^{26}$--$10^{30}\,\mathrm{cm^2\,s^{-1}}$ changes
the residence time of the injected leptons and therefore the fraction of
their kinetic energy that is deposited through Coulomb losses. The limits change monotonically with $D_0$
(Figure~\ref{fig:transport}, left): larger diffusion coefficients imply
shorter residence times and weaker calorimetric limits. At
$D_0=10^{26}\,\mathrm{cm^2\,s^{-1}}$, the envelope lies close to the
loss-dominated limit, indicating that most of the injected lepton energy is
retained long enough to be thermalised locally. At the adopted diffusion coefficient
$D_0=10^{27}\,\mathrm{cm^2\,s^{-1}}$, the core remains only partly calorimetric, with
a diffusive-to-loss-only heating ratio of about $0.34$--$0.98$ across the
clusters that set the envelope. By
$D_0\gtrsim10^{29}\,\mathrm{cm^2\,s^{-1}}$, escape suppresses the deposited
power strongly enough that the cool-core upper limit weakens substantially over a
large part of the mass range.

Figure~\ref{fig:transport} (right) shows these limits in the
$(\Mpbh,D_0)$ plane. The dashed horizontal line marks the adopted diffusion coefficient, $D_0=10^{27}\,\mathrm{cm^2\,s^{-1}}$. It is not an observational measurement for these cluster cores. The white
$f_{\rm PBH}^{\max}=1$ contour separates the region in which the local
calorimetric calculation constrains only a subdominant PBH fraction from the
region in which the cooling budget still permits PBHs to account for all of
the dark matter. In the line plot, portions of the curves with
$f_{\rm PBH}^{\max}>1$ are omitted because they do not provide an abundance
constraint. In the two-dimensional map, the same unconstraining region is saturated at
$\log_{10}f_{\rm PBH}^{\max}=0$. The curvature of the boundary arises
directly from the coupled mass dependence of the Hawking spectrum, the
Coulomb loss time, and the escape time. This shows where Coulomb losses become less important than particle escape in the adopted local transport model.

\section{Discussion}
\label{sec:discussion}

The Hawking spectra and X-ray cooling luminosities can be calculated from the inputs used here. The PBH abundance limit depends more strongly on how long the leptons remain in the core and on the assumed central dark-matter density. These two uncertainties determine how the cluster result should be interpreted.

\subsection{Physical interpretation of the cluster limits}
\label{sec:scope}

Cool-core calorimetry is complementary to, rather than numerically stronger
than, the leading Galactic and cosmological constraints. Galactic analyses
benefit from a large dark-matter column and access to several radiative and
charged-particle products, while cosmological and intergalactic-medium
studies accumulate the effects of Hawking injection over much longer
timescales. As seen in Figure~\ref{fig:money}, the corrected cluster envelope
therefore lies above the strongest Voyager, $511\,\mathrm{keV}$, and recent
multi-messenger limits over most of the relevant mass range. The cluster test nevertheless probes a different environment and observable. Galactic charged-particle limits depend on diffusion, reacceleration, heliospheric transport, interstellar gas and radiation fields, and the Milky Way dark-matter distribution. Positron-annihilation searches add uncertainties associated with slowing, annihilation channels, and spatial templates, while diffuse-photon studies require foreground and unresolved source modelling. Cool-core calorimetry instead asks whether a persistent population of Hawking-produced leptons can be accommodated within the measured radiative budget of a dense, spatially resolved plasma. Its dominant uncertainties are consequently associated with the central dark-matter profile, the thermal emissivity, and the fraction of lepton energy deposited before escape.

Several conclusions are largely independent of these cluster-scale
uncertainties. The separation between the exact-primary correction and the
additional unstable-particle contribution in Figure~\ref{fig:spectrum}
therefore resolves a particle-accounting ambiguity that does not depend on
the cluster sample. Likewise, the isothermal-$\beta$ hydrostatic expression
in Equation~\eqref{eq:hse} describes the total gravitating density and cannot
serve directly as the PBH source profile. The negative baryon-subtracted
residual in NGC~4636 (Figure~\ref{fig:profile}) makes this inconsistency
explicit and removes the former hydrostatic PBH branch from the physical
analysis. The shell-dependent cooling calculation also changes the inferred radiative losses. Using the shell-dependent plasma emissivities raises the central luminosity by an object-dependent factor and retains the line emission that is especially important in low-temperature systems. This correction cannot be represented by one universal bolometric factor and motivates the use of matched density, temperature, and abundance profiles for the clusters that control the envelope.

The numerical abundance limit is less certain. With an NFW halo, a $2\,\mathrm{kpc}$ aperture, and
$D_0=10^{27}\,\mathrm{cm^2\,s^{-1}}$, the envelope reaches
$f_{\rm PBH}\simeq1.1\times10^{-5}$ near
$\Mpbh\simeq10^{15}\,\mathrm{g}$. Its normalisation changes by factors of
several across the published central-halo models and varies still more
strongly across the transport grid. Figures~\ref{fig:profile} and~\ref{fig:transport} show that changing the dark-matter profile or diffusion coefficient matters very significantly. The numerical limit must therefore be stated with its halo, aperture, and diffusion assumptions.

\subsection{Other radiation and heating processes}
\label{sec:radiative_feedback}

The particles that dominate Coulomb heating need not produce an equally
strong observable in another waveband. For an electron of Lorentz factor
$\gamma$, the characteristic synchrotron frequency is approximately
\begin{equation}
 \nu_c\simeq4.2\,\Bmug\gamma^2\,\mathrm{Hz},
 \label{eq:synchfreq}
\end{equation}
up to the usual pitch-angle factor \cite{RybickiLightman}. Here $\gamma$ is the lepton Lorentz factor and $B_{\mu{\rm G}}=B/(1\,\mu\mathrm{G})$ denotes the magnetic field expressed in microgauss. The
heating-weighted leptons identified in Figure~\ref{fig:spectrum} therefore
radiate mainly below conventional GHz mini-halo frequencies unless they are
reaccelerated. Low-frequency Galactic synchrotron constraints can become
powerful when reacceleration is included in the propagation model
\cite{DuZhou2026}, but applying the same argument to a cluster core would
require an explicit treatment of turbulence, magnetic-field structure, and
stochastic acceleration rather than a simple rescaling with field strength. The positron-annihilation channel requires a separate calculation for the
same reason. The present heat budget excludes positron rest-mass energy, and
the low optical depth of the fiducial cores prevents the annihilation photons
from forming a trapped local reservoir. A cluster $511\,\mathrm{keV}$ search
would instead depend on positron slowing, the thermal and nonthermal phases
in which annihilation occurs, photon escape, and instrumental backgrounds.
Galactic line limits and the cluster calorimetric upper limit may therefore be
compared as independent probes of the same Hawking source, but they cannot be
combined as measurements of the same deposited power.

Astrophysical feedback enters the calorimetric inequality more directly.
Cavities, shocks, sound waves, turbulence, and precipitation-regulated active galactic nucleus
activity can supply part of the energy required to offset radiative cooling
\cite{McNamara2007, Fabian2012, Gitti2012, HlavacekLarrondo2022, Voit2015,
Zhuravleva2014}. Thermal conduction may also contribute to the heating budget, although the survival of thermal gas plasma structures disfavors dominant heating by isotropic conduction \cite{Mitra2026}. A securely measured contribution deposited within the same
aperture would reduce the budget available to PBHs and tighten
Equation~\eqref{eq:ceiling}. Existing cavity powers, however, are generally
measured over radii much larger than $2\,\mathrm{kpc}$ and represent an
average over an evolving feedback cycle \cite{Birzan2004, Rafferty2006, Wise2007, David2009}. Subtracting the full
cavity power from the central cooling luminosity would therefore mix
different spatial and temporal scales. Setting $L_{\rm other}=0$ avoids this
mismatch and retains the most conservative form of the calorimetric upper limit.

\subsection{Improvements needed for statistical limits}
\label{sec:future}

A full spherical solution of Equation~\eqref{eq:fulltransport}, with the outer transport boundary beyond the cooling aperture, is needed to test the local escape approximation. Such a calculation would follow particles across the
aperture boundary, include leptons injected at larger radii that diffuse
inward, and allow the energy dependence of the diffusion coefficient to be
tested directly. Comparing this solution with the mean-first-passage model
over representative gas and halo profiles would establish both the
magnitude and direction of the transport bias in the local escape model.

A statistical limit also requires central dark-matter models measured separately for each of the clusters for the systems that define the envelope. EXO~0422 and the
leading runners-up should be analysed with consistently normalised cored,
NFW-like, and contracted halos, while propagating uncertainties in stellar
mass-to-light ratio, centring, halo mass, and concentration. The NGC~4636
mass models demonstrate the size of the profile effect, but they cannot
be transferred directly to a different cluster. The thermodynamic and halo uncertainties must then be propagated before the sample minimum is taken. A joint analysis would draw the correlated parameters for every cluster, recompute the individual upper limits, and construct the envelope separately in each realization. Such a calculation could yield confidence or credible intervals and show which clusters most often give the tightest limits. This procedure would also quantify any selection bias introduced by taking the minimum across a heterogeneous sample.

A homogeneous reprocessing of the central X-ray data would strengthen the
same programme. The most useful targets are nearby cool cores with well-resolved X-ray emissivity and independently measured inner dark-matter profiles. ACCEPT~2.0 and modern high-resolution X-ray analyses can
improve the thermodynamic side, while stellar kinematics and spatially
resolved mass models constrain the PBH source term. A smaller sample with resolved central profiles may be more useful than a larger sample with poorly measured cores.

Finally, extended mass functions should continue to be expressed in terms
of the current distribution unless Hawking evolution is included
explicitly. A formation-era spectrum must be transported through the
mass-loss relation and its Jacobian before being inserted into
Equation~\eqref{eq:emf}. Near the evaporation scale, this mapping can distort
an initially log-normal distribution and generate a pronounced
low-present-mass tail. The hatched region in Figure~\ref{fig:emf} therefore
marks the domain in which an evolution calculation is required, rather than
a direct exclusion of the corresponding formation-era masses.

\section{Summary}
\label{sec:conclusions}

We have calculated PBH heating in galaxy-cluster cool cores using complete Hawking electron--positron spectra, shell-dependent X-ray cooling, dark-matter source profiles, and a local estimate of particle escape. The main results are summarised as follows:

\begin{enumerate}

\item Relative to the analytic primary approximation, the largest correction to the electron--positron emission spectrum arises from the exact numerical primary spectrum. Decays and hadronisation provide an additional contribution at lower energies, which becomes more important for lower PBH masses.

\item The isothermal-$\beta$ hydrostatic expression used in the previus works describes the total gravitating density, not the dark-matter density. In systems with published stellar mass models, its central baryon-subtracted residual becomes negative. The associated hydrostatic PBH limit is therefore not a physical dark-matter constraint and is retained only as a diagnostic of the former construction.

\item Using ACCEPT emissivities, catalogue NFW halos,
$R_{\rm ap}=R_{\rm tr}=2\,\mathrm{kpc}$, and
$D_0=10^{27}\,\mathrm{cm^2\,s^{-1}}$ with $\delta=0$, the deterministic
22-system envelope gives the upper limit
$f_{\rm PBH}\simeq1.1\times10^{-5}$ near
$\Mpbh\simeq10^{15}\,\mathrm{g}$. This is an upper limit for the adopted halo and escape model, not a 90 or 95 per cent confidence-level exclusion.

\item The transport calculation produces the largest quantified variation for the adopted parameters. The cores approach the loss-dominated regime for $D_0\sim10^{26}$--$10^{27}\,\mathrm{cm^2\,s^{-1}}$, pass through a broad region of partial energy deposition, and become increasingly escape-dominated by $D_0\gtrsim10^{29}\,\mathrm{cm^2\,s^{-1}}$. 

\item Published central-halo dark-matter profiles for NGC~4636 shift the inferred constraint by factors of several, demonstrating the effect of the inner dark-matter profile. Changing the aperture between $1$ and $10\,\mathrm{kpc}$ produces a smaller but still appreciable mass-dependent variation. These physical changes are much larger than the numerical integration error and the leave-one-out variation of the sample envelope.

\item For extended mass functions, every finite positive monochromatic
response contributes to the inverse-limit integral, including values with
$f_{\rm max}>1$. Broad distributions can produce
stronger constraints at large median mass by sampling the rapidly increasing
low-mass Hawking emission, while probability outside the monochromatic
support weakens the result near the lower grid boundary. Because the minima
occur in the rapid-evolution regime, these limits apply to PBH mass distributions at the epoch of observation and cannot be applied directly to unevolved formation-era log-normal populations.

\end{enumerate}

Cool-core clusters do not currently set the strongest numerical limits on evaporating PBHs, but they probe the same Hawking source through a different observable and a different set of environmental assumptions. Their value lies in converting the measured thermodynamic state of a dense intracluster plasma into a local energy-budget test. The stated halo and escape assumptions are therefore part of the numerical result. A statistical constraint would require full spatial lepton transport, measured inner dark-matter profiles for the clusters setting the limit, and a joint treatment of the X-ray and halo uncertainties. A similar energy-budget calculation could test other persistent sources of MeV-scale leptons, provided their spatial injection and transport are specified.

\begin{acknowledgments}
We thank the anonymous referee for their constructive comments that have improved the overall clarity and presentation of the paper. R.S. and S.M. acknowledge the support of the Department of Atomic Energy, Government of India, under project no. RTI4019. We acknowledge the use of the PBHbounds ~\cite{PBHbounds} for different astrophysical constraints shown in Fig.\ref{fig:money}. This work made use of \texttt{OverCite} \citep{Shariat2026}, an in-editor citation tool for \LaTeX. Parts of the code debugging and text editing were assisted by Claude (Anthropic), used as an AI coding assistant; the authors verified the scientific content, calculations, references, and final text.
\end{acknowledgments}

\appendix

\section{Energy-loss rates and numerical checks}
\label{app:microphysics}

With the total electron energy $E$ expressed in GeV,
$\gamma=E/(m_ec^2)$, thermal electron density $\nth$ in
$\mathrm{cm^{-3}}$, with $\Bmug=B/(1\,\mu\mathrm{G})$, cluster redshift $z$, the loss rates used in
the calculation are
\begin{align}
 b_{\rm syn} &=
 0.0254\times10^{-16} E^2 \Bmug^2,
 \nonumber\\
 b_{\rm IC} &=
 0.25\times10^{-16} E^2(1+z)^4,
 \nonumber\\
 b_{\rm brem} &=
 1.51\times10^{-16}\nth
 \left[
 0.36+\ln\!\left(\frac{\gamma}{\nth/(1\,\mathrm{cm^{-3}})}\right)
 \right],
 \nonumber\\
 b_{\rm Coul} &=
 6.13\times10^{-16}\nth
 \left[
 1+\frac{1}{75}\ln\!\left(\frac{\gamma}{\nth/(1\,\mathrm{cm^{-3}})}\right)
 \right],
 \label{eq:losses}
\end{align}
in units of $\mathrm{GeV\,s^{-1}}$. These numerical expressions take $E$ in GeV and $n_{\rm e}^{\rm th}$ in $\mathrm{cm^{-3}}$. As written explicitly, the logarithms have dimensionless arguments. The inverse-Compton term includes the cosmic microwave background (CMB)
radiation field only. The magnetic field is taken to be spatially constant,
with
\begin{equation}
\begin{split}
 B_0=11\,\mu\mathrm{G}\,\epsilon^{-1/2}
 \left(\frac{n_0}{0.1\,\mathrm{cm^{-3}}}\right)^{1/2}\\
 \times\left(\frac{k_BT_0}{2\,\mathrm{keV}}\right)^{3/4},
 \qquad \epsilon=0.5.
\end{split}
 \label{eq:Bfield}
\end{equation}
Here $B_0$ is the assumed spatially constant field amplitude, $n_0$ and $T_0$ are the central gas parameters introduced above, and $\epsilon=0.5$ is the dimensionless normalization parameter of this magnetic-field prescription. The field is not independently measured for each cluster. The adopted field changes the competition between Coulomb and radiative
losses but is not independently marginalized. Synchrotron and
inverse-Compton losses are evaluated in the relativistic approximation,
whereas the electron kinetic threshold is imposed explicitly in the
injection spectrum and heating integral. Nonphysical negative values
produced by extrapolating the logarithmic loss approximations outside their
valid range are removed numerically.

At each radius, Equation~\eqref{eq:localtransport} is integrated from high to
low energy using the integrating-factor solution of the steady-state
loss--escape equation. The native \textsc{BlackHawk} spectra are interpolated
only within their positive energy support, without extrapolation beyond the
tabulated endpoints. Interior zero-valued bins are retained, and the final
positive bin defines the numerical upper boundary. The radial integration
uses the analytic density profile and the shell-matched plasma emissivity on
a common grid.

The calculation uses 700 energy points and 100 radial points.
Increasing the resolution to 1200 energy points and 180 radial points changes
the monochromatic sample envelope by less than $0.4\%$ over the full mass
grid. We also remove the cluster defining the minimum at each PBH mass and
recompute the envelope; the largest weakening is a factor of $1.3$.
Table~\ref{tab:validation} summarizes these numerical and sample-level
checks. They establish reproducibility within the adopted model but do not
represent uncertainties in the halo or transport prescription.

\begin{table}[t]
\caption{
Numerical checks for the adopted calculation. The diffusive-to-loss-only
ratio is evaluated for the systems that define the fiducial sample envelope.
}
\label{tab:validation}
\centering
\begin{tabular}{lc}
\toprule
Diagnostic & Result \\
\midrule
High-resolution envelope shift & $<0.4\%$ \\
Maximum winner-removal weakening & $1.3$ \\
Diffusive/loss-only heating ratio & $0.34$--$0.98$ \\
Transport grid &
$10^{26}$--$10^{30}\,\mathrm{cm^2\,s^{-1}}$ \\
\bottomrule
\end{tabular}
\end{table}

\section{Cluster sample and radial resolution}
\label{app:sample}

Table~\ref{tab:sample} lists the 22 systems entering the numerical
envelope. The quantity $r_{\Lambda,1}$ is the outer radius of the innermost
ACCEPT spectral shell and indicates whether the emissivity is spectrally
resolved within the fiducial $2\,\mathrm{kpc}$ aperture. The imaging-based
density model can be evaluated continuously, whereas the temperature,
metallicity, and cooling function remain fixed within each spectral shell.
NGC~1550 is omitted because the bolometric emissivity required by the
calculation is unavailable in the adopted public product.

\begin{table*}[t]
\caption{
Numerical sample and deterministic input quantities. The cooling luminosity
$L_{\rm cool}$ is integrated within $2\,\mathrm{kpc}$ and is given in units
of $10^{40}\,\mathrm{erg\,s^{-1}}$; $M_{200}$ is given in units of
$10^{14}M_\odot$. The listed NFW quantities are scaling-relation reference estimates
and should not be interpreted as direct measurements of the inner
dark-matter profile.
}
\label{tab:sample}
\centering
\scriptsize
\setlength{\tabcolsep}{3.5pt}
\begin{tabular}{lccccccccc}
\toprule
System & $z$ & $k_BT_0$ & $n_0$ & $r_c$ & $\beta$
& $r_{\Lambda,1}$ & $L_{\rm cool}$ & $M_{200}$ & $c_{200}$ \\
& & [keV] & [cm$^{-3}$] & [kpc] & &
[kpc] & [$10^{40}$] & [$10^{14}M_\odot$] & \\
\midrule
2A0335 & 0.0349 & 0.99 & 0.055 & 33.0 & 0.575 & 3.26 & 3.814 & 3.40 & 3.76 \\
A133 & 0.0569 & 1.62 & 0.028 & 45.0 & 0.530 & 5.12 & 1.372 & 4.07 & 3.66 \\
A1795 & 0.0616 & 3.04 & 0.029 & 78.0 & 0.596 & 5.66 & 1.215 & 8.21 & 3.45 \\
A2029 & 0.0767 & 3.55 & 0.039 & 83.0 & 0.582 & 6.85 & 3.004 & 13.49 & 3.28 \\
A2052 & 0.0348 & 1.02 & 0.029 & 36.0 & 0.526 & 3.46 & 0.912 & 3.12 & 3.78 \\
A2199 & 0.0302 & 1.35 & 0.008 & 139.0 & 0.655 & 2.96 & 0.104 & 4.83 & 3.65 \\
A2204 & 0.1523 & 3.39 & 0.051 & 67.0 & 0.597 & 13.08 & 4.087 & 14.84 & 3.16 \\
A2597 & 0.0852 & 2.31 & 0.036 & 57.0 & 0.633 & 7.57 & 1.722 & 4.17 & 3.61 \\
A262 & 0.0161 & 0.85 & 0.008 & 41.0 & 0.443 & 1.64 & 0.115 & 1.87 & 3.98 \\
A3112 & 0.0750 & 2.65 & 0.035 & 61.0 & 0.576 & 6.76 & 1.941 & 5.41 & 3.55 \\
A3581 & 0.0214 & 1.02 & 0.016 & 35.0 & 0.543 & 2.17 & 0.323 & 1.31 & 4.09 \\
A4059 & 0.0460 & 0.97 & 0.012 & 89.0 & 0.582 & 4.59 & 0.183 & 4.54 & 3.65 \\
A478 & 0.0900 & 3.01 & 0.035 & 98.0 & 0.613 & 8.14 & 1.864 & 11.06 & 3.32 \\
A496 & 0.0328 & 1.02 & 0.041 & 30.0 & 0.484 & 3.09 & 2.230 & 5.75 & 3.60 \\
A85 & 0.0556 & 2.04 & 0.026 & 82.0 & 0.532 & 5.12 & 1.122 & 8.05 & 3.46 \\
EXO0422 & 0.0390 & 2.61 & 0.007 & 142.0 & 0.722 & 3.71 & 0.066 & 2.50 & 3.85 \\
Hydra A & 0.0538 & 2.62 & 0.036 & 50.0 & 0.573 & 5.26 & 1.796 & 3.25 & 3.74 \\
MKW3S & 0.0450 & 3.04 & 0.019 & 66.0 & 0.581 & 4.36 & 0.526 & 3.99 & 3.69 \\
MKW4 & 0.0200 & 1.49 & 0.029 & 11.0 & 0.440 & 1.89 & 2.237 & 1.36 & 4.08 \\
NGC4636 & 0.0037 & 0.42 & 0.017 & 6.0 & 0.491 & 0.32 & 0.330 & 0.37 & 4.59 \\
NGC5044 & 0.0090 & 0.73 & 0.035 & 11.0 & 0.524 & 0.45 & 1.247 & 0.60 & 4.40 \\
NGC507 & 0.0165 & 0.94 & 0.012 & 19.0 & 0.444 & 0.82 & 0.161 & 0.79 & 4.28 \\
\bottomrule
\end{tabular}
\end{table*}

\section{Finite mass range and PBH mass evolution}
\label{app:massfunction}

For a monochromatic calculation supported over
$[M_{\rm min},M_{\rm max}]$, where $M_{\rm min}$ and $M_{\rm max}$ are the lowest and highest calculated current masses, the fraction of a log-normal distribution lying
inside the tabulated mass interval is
\begin{equation}
\begin{split}
 F_{\rm sup}(\mu,\sigma)=\frac{1}{2}\Biggl[
 \operatorname{erf}\!\left(
 \frac{\ln(M_{\rm max}/\mu)}{\sqrt{2}\sigma}
 \right)\\
 -\operatorname{erf}\!\left(
 \frac{\ln(M_{\rm min}/\mu)}{\sqrt{2}\sigma}
 \right)\Biggr].
\end{split}
 \label{eq:support}
\end{equation}
The fraction $F_{\rm sup}$ measures how much of the mass distribution lies inside the calculated interval. It is not used to rescale the distribution. The mass-function integral is not renormalized by $F_{\rm sup}$. Probability
outside the monochromatic grid remains part of the normalized distribution
but contributes zero inverse sensitivity.

Within the calculated interval, every finite positive value of
$f_{{\rm max},i}(M)$ contributes to Equation~\eqref{eq:emf}, including
values greater than unity. A point with $f_{{\rm max},i}>1$ does not exclude
a monochromatic PBH abundance, but it still corresponds to a nonzero heating
response and enters the extended-mass integral with weight
$1/f_{{\rm max},i}$. Only after the integral has been evaluated is a result
with $f_{{\rm ext},i}\geq1$ classified as unconstraining. Invalid or
nonpositive monochromatic entries, together with masses outside the
tabulated support, contribute zero inverse sensitivity.

The distribution in Equation~\eqref{eq:lognormal} is explicitly defined at
the epoch of observation. A mass-fraction distribution specified at formation cannot be converted into a current mass-fraction distribution by a number-conserving Jacobian alone, because PBHs lose mass. If $\psi_{\rm form}$ is normalized by the initial PBH mass density, the current mass-fraction distribution of the surviving population is
\begin{equation}
 \psi_{\rm now}(M)=\frac{1}{\mathcal A}\,\frac{M}{M_{\rm form}(M)}\,\psi_{\rm form}\!\left[M_{\rm form}(M)\right]\frac{\mathrm{d}M_{\rm form}}{\mathrm{d}M},
 \label{eq:mass_mapping}
\end{equation}
where $\mathcal A$ is the integral of the unnormalized right-hand side over surviving PBH masses. The distribution must be evolved and renormalized in this way before being inserted into Eq.~\eqref{eq:emf}. Near the evaporation
scale, this mapping can strongly distort an initially log-normal
distribution and generate a low-present-mass tail. The hatched region in
Figure~\ref{fig:emf} therefore identifies a domain requiring an explicit
evolution calculation rather than a hard exclusion of the corresponding
formation-era masses.

\bibliography{refs_corrected}
\end{document}